# Decoding Collaboration: An Open-Source Tool for Identifying Contributing Members in Student Groups

**Piyanuth Saithanu**[a], **Brandon Cachapero**[b], **David Tan**[c],* and **Mar Andriel Umali**[d]

[a] Business School, University of Technology Sydney, Sydney, Australia

[b] College of Business, De La Salle University, Manila, Philippines

[c] Department of Applied Finance, Macquarie University, Sydney, Australia

[d] School of Aviation, UNSW Sydney, Sydney, Australia

* Corresponding author: dtan@mq.edu.au

**Author contributions.** Brandon Cachapero developed the GroupWork Optimiser web tool. All authors contributed to the design of the procedure and to the manuscript.

**Acknowledgements.** The authors thank Christine Chinchen, Billy Chan and Jacquelyn Humphrey for comments and suggestions. All remaining errors are our own.

## Abstract

The determination of optimal group size in collaborative learning is a persistent challenge for educators, often complicated by varying cultural contexts, subject complexities, and student maturity levels. While literature suggests smaller groups generally mitigate social loafing, fixed heuristics (e.g., “groups of four”) may not be universally applicable across different educational environments. This paper presents a quantitative framework and an accessible web-based tool that allows educators to determine which group members contribute to group assessment outcomes in their specific classroom context. We develop a ranking test that assesses whether the academic standing of each group member is reflected in the group’s performance, with its distribution obtained by Monte Carlo permutation. Using 320 simulated classroom conditions in which the true contribution of each member is known, we show that the intuitive approach of testing each member on their own is misleading: it reports a non-contributing member as significant in up to 67 percent of classrooms, and this worsens as class size grows. An incremental version, which asks whether each member adds anything beyond the members ranked above them, keeps such false alarms between 6 and 10 percent, but it needs many groups to detect members who contribute only modestly, so its estimate is best read as a lower bound. By providing an open-access tool that runs this procedure on educators’ own class data, we empower institutions to move beyond anecdotal group-sizing toward a data-driven, context-aware pedagogical strategy.

# 1. Introduction

As educators, it is well-known that groupwork assessment items commonly elicit a negative response from students. This is often due to students’ past experiences of adverse behaviors that frequently arise from game-playing within the rules of a group assessment, such as free-riding, social loafing, and the sucker-effect (Kravitz and Martin 1986; Livingstone and Lynch 2000; Schippers 2014). Experienced educators have developed tools – such as peer-assessment, self-reflection tasks, and teamwork induction protocols – to mitigate these behaviors to some extent (Kamau and Spong 2015; Ohland et al. 2012; Conway et al. 1993). Fewer researchers have considered optimal group sizes, despite the well-known tension between a more diverse set of skills and manpower versus coordination difficulties and inefficiencies in larger groups. Arguably, larger group sizes exacerbate game-playing as social loafing and diffusion of responsibility are more prominent (Tosuntas 2020). Regardless, groupwork is an important learning tool for students and will continue to play a significant role in secondary and tertiary education programs, not least in business schools where team-based projects are a staple of both undergraduate and MBA curricula.

In the academic setting, groupwork has been defined by Ettington and Camp (2002) as a graded assessment that provides students with an avenue to work collaboratively during and outside of class. Groupwork is considered a form of active learning, wherein students are responsible for their own attainment of knowledge, motivation, progress, and reflection (Collins and O’Brien 2003; Entwistle 1992). Importantly, students have a critical influence on their group members’ own learning experiences and motivation (Eisenkopf 2010). This is congruent with the concept of situated learning, where members are more motivated to learn by actively being immersed in the environment where the lessons are applied (Raelin 2006; Tusting 2012). As groupwork allows individuals to interact and collaborate, students are better able to share their skills among their peers who, more often than not, exhibit heterogeneity in their experiences, ideas, and perceptions. This is consistent with the mechanics of distributed cognition wherein the collaborative efforts of the group allow each member to bridge their knowledge gap by pooling together the group’s collective expertise (Spraggon and Bodolica 2017). This form of learning complements the unidirectional nature of traditional lectures (Hafira 2018; Kennedy-Clark, Kearney, and Galstaun 2017) and follows Vygotsky’s (1978) concept of zone of proximal development that explains how one can further enhance their learning through the guidance of someone more knowledgeable on the subject matter.

However, there exist some common disadvantages to working in groups. The most frequent problem is the unequal efforts exerted by its members, commonly caused by *social loafing* and/or *free riding*. Social loafing occurs when a member reduces their effort and contribution due to a lack of identification and sense of responsibility in the group (Kravitz and Martin 1986; Stogdill 1959). This phenomenon is more prominent in tasks that involve combining individual contributions towards a group grade. This is in contrast to individual work in which one is wholly responsible for the outcome (Williams, Harkins, and Latané 1981). Free riding, on the other hand, exists when non-performing members reap the benefits of the group’s collective success regardless of their own effort (Morris and Hayes 1997). In essence, social loafing eventually leads to free riding and is the reason why some authors use these terms interchangeably (El Massah 2018; Maiden and Perry 2011). The *sucker effect* occurs when an otherwise productive member lessens their effort in response to other group members engaging in free riding. Rather than increasing their contribution to compensate for the free riders, the competent group member may instead calculate how much effort is required to ensure that they are on par with their peers so as to not feel like a “sucker” (Schippers 2014).

Given that free riding is not uncommon, competent individuals may find themselves demotivated to be fully engaged when their contributions go unrecognised or unnoticed (Chen, Zhang, and Latimer 2014; Freeman and Greenacre 2011). It is critical for educators and management to identify the contributions of each group member and to evaluate the effectiveness of the group. The most common methods for achieving this are peer assessments and self-evaluations (Ohland et al. 2012; Maiden and Perry 2011). The concept of being evaluated by your peers prompts group members to be productive as it reduces social loafing and increases individual responsibility (Aggarwal and O’Brien 2008).

However, peer evaluations and self-assessments may produce biased results that may be influenced by underlying social conditions. Examples are the lack of group norms, lack of a team governance structure, and communication difficulties of certain students, for example, those whose English is not their first language (Hall and Buzwell 2013). Another underlying concern is *friendship bias* or reciprocity, where students are less likely to provide a realistic rating if a subset of members are friends, as their attitudes towards evaluating their peers could, in large part, rely on their social interactions (Magin 2001; Panadero, Romero, and Strijbos 2013). This is tied with collusion, when students agree to give each other identical ratings so as to avoid penalties (Macdonald 2011; Parsons and Drew 1996). In contrast, some peer-evaluations may be driven by competitive self-interest, while other individuals may overestimate their own contributions (Johnston and Miles 2004) which may, in turn, bias their assessment of their peers (White, Novak, and Hoffman 2014).

Most studies on groupwork performance have primarily focused on qualitative measures of member contributions (Bishop et al. 2014; Freeman and Greenacre 2011; Havenga 2018; Tymon 2013; Yurdabakan 2016). The advantage of a quantitative approach based on assessment marks that instructors already hold is an assessment of member contributions that does not rely on students’ own perceptions. Importantly, quantitative modelling can be employed to inform group sizes. Anecdotally, there have been educators who have formed group sizes of 15 for a project, which likely exacerbates free-riding, social loafing, the sucker-effect, and other adverse issues in group dynamics. By identifying how many group members actually contribute, educators will be better able to mitigate these problems.

While existing literature offers general guidelines – often citing sizes of three to five as optimal (Rosales and Soldner 2018) – these recommendations are frequently treated as universal heuristics. In practice, the “ideal” group size is likely highly sensitive to contextual variables. The social loafing literature has long shown that loafing varies with the task, the group, and culture; for example, loafing is weaker among participants from collectivist societies, particularly when they work with in-group members (Earley 1989, 1993; Karau and Williams 1993). A cohort of first-year undergraduates in an individualistic culture may experience social loafing in groups of five, whereas postgraduate students in a collectivist culture might coordinate effectively in groups of six. Consequently, rigid prescriptions for group size may lead to suboptimal learning environments.

This paper shifts the focus from seeking a universal “magic number” to providing a methodology for local optimization. We posit that the relationship between individual academic ability and group performance is the key indicator of group efficiency. If a group assignment reflects the collective effort of all members, there should be a statistical relationship between the academic ability of all members and the final result. Conversely, if the inclusion of a 5th or 6th member adds nothing to explaining the group outcome, it suggests redundancy or social loafing.

In the current study, we develop a ranking test that determines whether the academic ranking of a given group member is statistically related to the ranking of the group’s assignment outcome, using Monte Carlo simulations to obtain its distribution. We then show that the obvious way of applying such a test – testing each group member on their own – is misleading. A strong group tends to have a strong fifth member as well, so the fifth member’s grade will line up with the group grade even when that member contributes nothing. We therefore propose an incremental version that asks whether each member adds anything beyond the members ranked above them.

To operationalise this, we develop a groupwork optimiser, a web-based tool powered by the incremental test and permutation-based Monte Carlo inference. This paper outlines the statistical methodology behind the tool and presents a simulation study with a known ground truth, so that we can verify whether the tool identifies the “saturation point” of contribution, and under which classroom conditions it can be trusted.

Our proposed statistical tool – the GroupWork Optimiser – provides instructors with insight into the free-rider problem of group work in their cohort, as it statistically determines which group members contribute to the group assignment outcome and which do not. That is, whether a fifth member in a group has any statistical impact on assignment outcomes, on average. With this, instructors can also inform the group size that is appropriate for their own cohort. Of course, the results will depend on the data that users upload onto the platform, as each classroom is unique. This paper uses simulated data only; we make no claim about how groups in any particular institution behave.

As a demonstration, we generate synthetic classrooms that mimic real gradebooks and find that – with 120 groups – testing each member on their own reports a member who contributes nothing as significant in 67 percent of classrooms. The incremental test reduces this to 10 percent. It is, however, cautious: it rarely detects members who contribute only a small share of the group outcome unless the instructor has a large number of groups, which in practice means pooling several offerings of a course.

## 2. Theoretical Framework and Design Objectives

This study aims to validate a quantitative instrument designed to detect students’ individual contribution to a group project’s outcome. The development of the GroupWork Optimiser is grounded in two core theoretical assumptions:

**Assumption 1 (The Signal-to-Noise Assumption):** In a functional group, the individual academic abilities of active contributors act as a “signal” that correlates with the group outcome. Conversely, the inclusion of non-contributing members (for example, social loafers and free riders) is simply statistical noise and will have little significance to the rank-order relationship with the group project outcome.

**Assumption 2 (The Detectability of Saturation):** There exists a measurable “saturation point” – a group size $k$ – beyond which the addition of a member (member $k+1$) fails to significantly increase the predictive power of the group’s aggregate ability.

The individual grade is a student’s performance in the weighted-average grade of their individual assessment tasks and is viewed as an estimate of their academic ability. Based on the individual grades, a rank-order is created within each group. The ranking of individual grades is assumed to reflect student ability relative to their group peers. For example, a student who is ranked first based on their individual assessments is assumed to be the academic top performer of the group.

Two caveats apply. First, the instrument detects contribution to the *assessed output* of the group, not learning. A member whose ability leaves no trace on the group grade may still benefit a great deal from working alongside more knowledgeable peers (Vygotsky 1978), so the saturation point is not necessarily the group size that maximises learning. Second, the instrument does not tell us *why* saturation occurs – social loafing, coordination difficulties, and stronger members revising the work of weaker members all produce the same pattern in the grades.

Based on these assumptions, the study pursues two validation objectives:

1. To construct a Ranking Test Statistic ($R$) capable of quantifying the alignment between individual potential and group performance, and a rule that converts the tests into an estimated saturation point.
2. To demonstrate, via synthetic validation, that this procedure can correctly identify the known “saturation point” from controlled datasets where the underlying contribution structure is pre-determined, and to identify the conditions under which it cannot.

# 3. Methodology

## 3.1 The ranking test

The first test is to determine whether the ranking of the group assignment grades is consistent with the ranking of the average individual grades of its group members. For simplicity, suppose there are three discrete grades for individual assessments – high, average and low – and three groups: Group A with members [Low, Average, Average], Group B with [Average, Average, High], and Group C with [High, High, Average]. Assuming group performance is directly related to individual academic ability, we would expect Group C to be ranked first in the group assessment task, Group B to be ranked second, and Group A to be ranked the poorest. This relationship assumes that each group member contributes equally towards the group assignment, and hence, the average of all group members’ individual assessment performance is related to the group assessment outcome.

We develop a statistical test to determine whether two rankings are similar. It is related to the paired t-statistic and Wilcoxon signed-rank tests, though it is adjusted to account for magnitude only (not direction) and two rank-order – rather than continuous – variables. The test statistic is the sum of absolute differences in rankings, which is known as Spearman’s footrule (Diaconis and Graham 1977):

$$R = \sum_{g=1}^{G} \left| r_{g,1} - r_{g,2} \right| \tag{1}$$

where $G$ is the number of groups in the set (classroom); $r_{g,1}$ is the rank position of group $g$ according to the group-average of individual assessment grades; and $r_{g,2}$ is the rank position of group $g$ in the group assessment outcome. The null hypothesis states that there is no relationship between the two rank-orders.

Referring to the previous example, suppose the ranking for the three groups based on the averages of the individual assessments is A = 3, B = 2, and C = 1. For the group assessment result, suppose the ranking is A = 2, B = 3, C = 1. The test statistic in this simple example is $R = |3 - 2| + |2 - 3| + |1 - 1| = 2$. If two sets of rankings are similar, R will be small, so the test is lower-tailed.

The distribution of the test statistic depends on the number of groups and on how many marks are tied, which is common when grades are rounded. As such, we obtain the distribution by Monte Carlo simulation. Holding both observed rankings fixed, we randomly re-pair the groups 499 times and recalculate R each time. This forms the distribution of R under the null hypothesis that the two rankings are unrelated, for the exact number of groups and pattern of ties in the data at hand. The p-value is the share of re-paired values of R that are as small as the observed one, counting the observed value itself (Phipson and Smyth 2010).

## 3.2 Testing individual group members

The ranking test can then be applied to individual group members. The natural comparisons are:

1. Group assignment ranking vs ranking of the top-performing group members
2. Group assignment ranking vs ranking of the second top-performing group members
3. Group assignment ranking vs ranking of the third top-performing group members, and so on for the fourth, fifth and sixth top-performing group members.

The idea is that a group member who is instrumental in the assignment outcome should produce a statistically significant test statistic, as that student’s ranking in the cohort influences the group assignment ranking. For example, if the top-performing student is the primary determinant of a group assignment grade, then the group with the smartest student in the cohort should perform the best, or among the best.

However, this marginal approach has a flaw. Group members are not independent of each other: a group whose top three members are strong will, on average, also have a stronger fifth member than a group whose top three members are weak. As a result, the fifth member’s ranking will line up with the group assignment ranking even when the fifth member contributes nothing – the test simply picks up that the fifth member belongs to a good group. The problem is made worse by the fact that individual grades are a noisy measure of ability, so the student who appears to be fifth-ranked may not truly be the fifth strongest. Section 5 shows that this marginal approach reports a non-contributing member as contributing far more often than the nominal 5% level would suggest.

## 3.3 The incremental test

To address this, we ask a different question for each member: does the $k$-th ranked member explain the group assignment outcome *beyond* the members ranked above them? For rank $k$, we regress the group assignment grade on the individual grades of the members ranked 1 to $k$, and test whether the coefficient on the $k$-th member’s grade is positive. A positive coefficient means that, holding the stronger members fixed, groups with a stronger $k$-th member do better in the group assignment.

The distribution of the test statistic is again obtained by simulation. We use the permutation approach of Freedman and Lane (1983): we fit the model without the $k$-th member, randomly reshuffle its residuals 499 times, add them back to the fitted values, and recalculate the t-statistic on the $k$-th member each time. This keeps the relationship between the group grade and the stronger members intact while breaking any link to the $k$-th member. For the top-ranked member, there is no one above them, and the test reduces to a simple permutation test of the relationship between the group grade and the top member’s grade. Only groups with at least $k$ members enter the $k$-th test, and a test is only run when there are enough groups to estimate the model.

### 3.4 Identifying the saturation point

The tests are applied sequentially. Starting from the top-ranked member, ranks 1, 2, 3, and so on are tested at the 5 percent level. The estimated saturation point is the last rank before the first insignificant test. For example, if ranks 1, 2 and 3 are significant and rank 4 is not, the estimated saturation point is 3, suggesting that a fourth member, on average, adds nothing to the group assignment outcome. An estimate of zero means that not even the top-ranked member’s grade is reflected in the group outcome.

### 3.5 Relative contribution of each member

It is likely that the relative importance of individual group members on the group assignment performance differ, such as the top-ranked member being the most important, the second-ranked member being less important, and so on. For the members up to the saturation point, we can optimise the weights of each member’s contribution to a group weighted average to minimise the $R$ test statistic. This creates the closest match between the group assignment rankings and the weighted average of individual member performance rankings. The weights are found by brute force: we calculate the weighted average grade of each group for every combination of weights (in increments of 0.05, summing to one), calculate $R$ against the group assignment rankings, and select the weights that produce the minimum $R$. The weights describe which members best predict the ordering of group outcomes; they are not a measure of the share of work each member did, and more than one set of weights can produce the same minimum $R$.

## 4. Simulation Design

As we do not use real student data, we generate synthetic classrooms in which the true contribution of each group member is known. This allows us to check whether the test correctly identifies the saturation point that we have planted, how often it gets it wrong, and in which direction.

### 4.1 Generating a classroom

Each simulated classroom has $G$ groups. Every student is given an underlying academic ability drawn from a standard normal distribution, and within each group the students are sorted from the strongest to the weakest. The group assignment outcome is a weighted sum of the members’ abilities plus noise that is unrelated to ability (for example, the difficulty of the topic or luck in marking):

$$y_g = \sum_{j=1}^{n_g} w_j \, a_{(j)} + \sigma_G \, \varepsilon_g, \qquad \varepsilon_g \sim N(0,1) \tag{2}$$

The weights $w$ determine how much each ranked member contributes. For a true saturation point $k^*$, the weights decline exponentially from the top-ranked member to the $k^*$-th member, and are zero for everyone ranked below $k^*$:

$$w_j \propto e^{-s(j-1)} \text{ for } j \leq k^*, \qquad w_j = 0 \text{ for } j > k^*, \qquad \sum_j w_j = 1 \tag{3}$$

The decay rate $s$ reflects the nature of the cohort. A steep decay ($s = 0.70$) represents a cohort where the top performer does most of the work, as might be expected in an undergraduate class where social loafing is prevalent. A flat decay ($s = 0.15$) represents a cohort where the contributing members share the work more evenly, as might be expected of an engaged MBA class. In smaller groups, the weights are rescaled to sum to one over the members present.

To mimic real gradebooks, each student’s individual grade is their ability plus measurement error (with a standard deviation of 0.5), converted to a familiar scale of $70 + 10 \times$ score. Both individual and group grades are then rounded, which creates tied grades. Importantly, group members are ranked by their *observed* individual grades, not their true ability, exactly as an instructor would rank them. This means that the student who appears to be the fifth-ranked member may not truly be the fifth strongest, and this source of error is built into all of our results.

## 4.2 Simulation factors

We vary six factors in a full factorial design, giving $5 \times 4 \times 2 \times 2 \times 2 \times 2 = 320$ classroom conditions.

| Factor | Levels | What it represents |
| --- | --- | --- |
| Number of groups, $G$ | 8, 15, 30, 60, 120 | From a small seminar to several pooled offerings of a large course |
| True saturation point, $k^*$ | 2, 3, 4, 5 | How many members genuinely contribute to the group grade |
| Decay of contributions, $s$ | Steep (0.70), flat (0.15) | A loafing-prone versus an engaged cohort |
| Group sizes | All groups of 6; mixed groups of 3 to 6 | Uniform versus uneven group formation |
| Group-level noise, $\sigma G$ | 0.5, 1.0 | How much of the group grade is unrelated to the members’ ability |
| Grade rounding | Whole marks; bands of 5 marks | Fine versus coarse grading, which controls the number of ties |

Each condition is replicated 500 times, and each test uses 499 permutations. Both the marginal test of Section 3.2 and the incremental test of Section 3.3 are evaluated under the same 320 conditions, so the two can be compared directly.

## 4.3 What we measure

For each condition we record:

- **Recovery rate:** how often the estimated saturation point equals the true saturation point.
- **Underestimation and overestimation:** how often the estimate is too low or too high. Underestimation would lead an instructor to shrink groups that are working well, while overestimation would hide free riding.
- **Power:** how often a member who genuinely contributes is found to be significant.

- **False alarms:** how often a member who contributes nothing is found to be significant. For a well-behaved test, this should be close to 5 percent.

## 5. Results

### 5.1 The marginal test is misleading

We first examine how often each test reports that a non-contributing member matters. The most telling case is the member ranked immediately below the true saturation point – for example, the fourth-ranked member when only the top three contribute. This member contributes nothing by construction, so a well-behaved test should find them significant about 5 percent of the time.

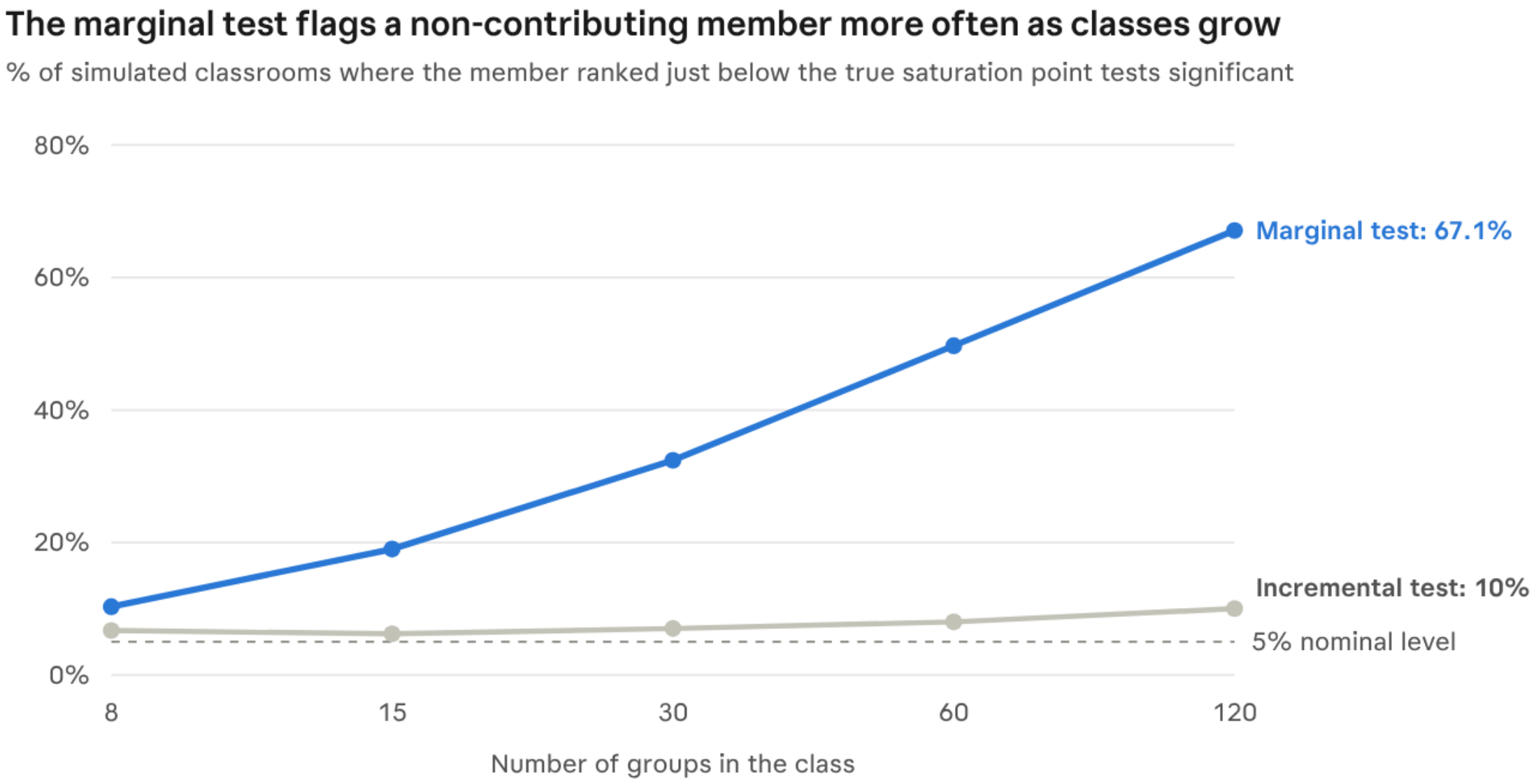

Figure 1. Simulation results, averaged over all conditions at each class size; 500 classrooms per condition.

As can be observed, the marginal test fails badly, and it gets worse as the class gets larger. With 8 groups it reports the non-contributing member as significant 10 percent of the time; with 60 groups this rises to 50 percent, and with 120 groups to 67 percent. That is, the more data the instructor has, the more confidently the marginal test points to a contribution that does not exist. This is the problem described in Section 3.2: the non-contributing member belongs to a strong or weak group, and the marginal test picks this up. As a result, the marginal test overestimates the saturation point in 64 percent of classrooms with 120 groups.

The incremental test does not suffer from this problem. Its false alarm rate for the same member stays between 6 and 10 percent across all class sizes, and for members ranked further below the saturation point it is 5 to 6 percent. The remaining excess at 120 groups comes from the measurement error in individual grades: because the fourth-ranked student is sometimes truly the third strongest, a little of the genuine signal leaks to the rank below. Importantly, the results are almost identical for whole marks and for grades rounded to bands of 5 marks, so the permutation approach handles tied grades well.

## 5.2 How often the saturation point is recovered

The incremental test is cautious: it rarely reports a contribution that does not exist, but it can miss contributions that do. Members who contribute a small share of the group outcome are hard to detect, especially in small classes.

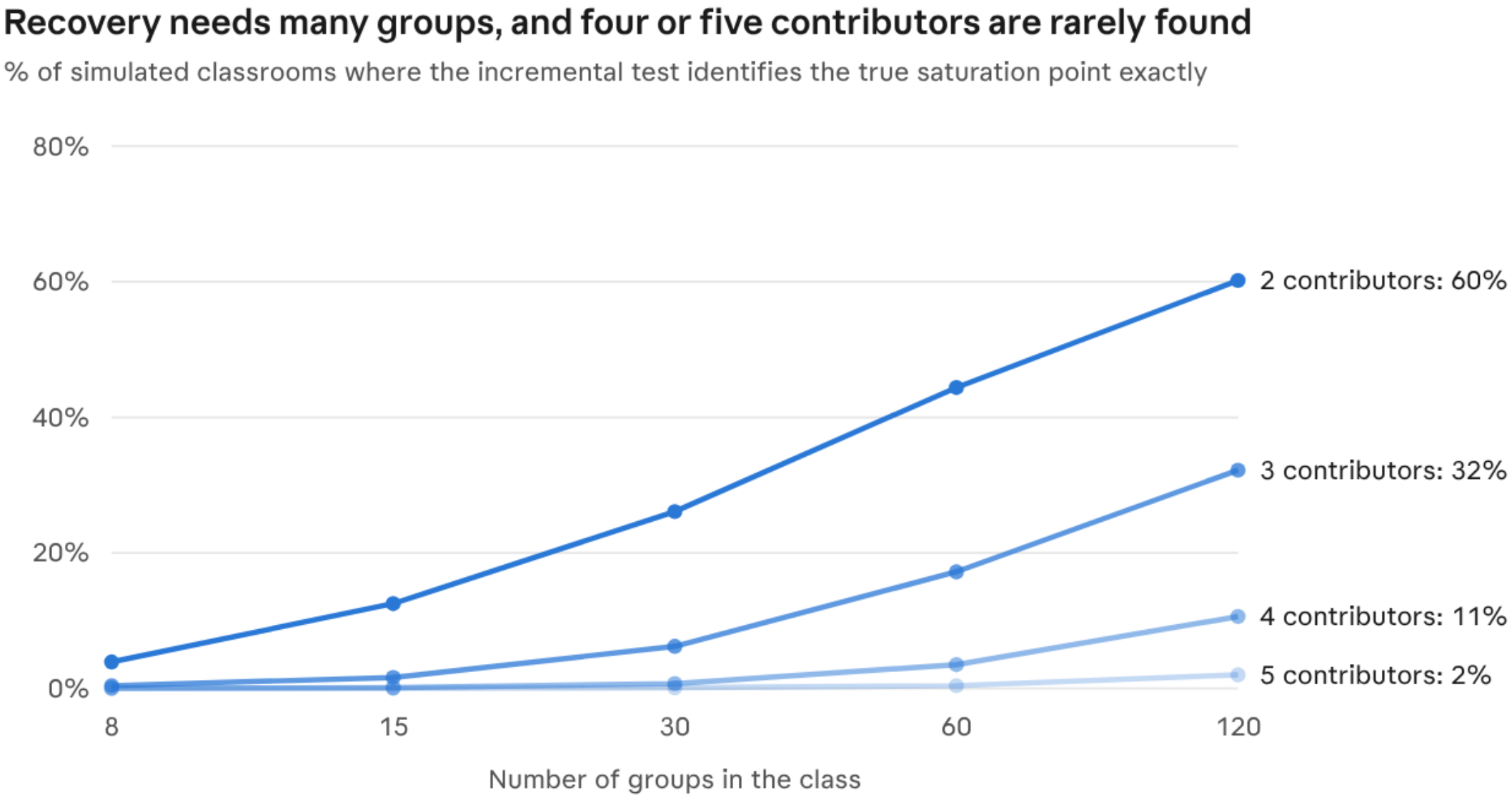

Figure 2. Incremental test; averaged over contribution decay, group sizes, noise and grade rounding; 500 classrooms per condition.

When only the top two members contribute, the incremental test recovers the saturation point in 26 percent of classrooms with 30 groups, 44 percent with 60 groups, and 60 percent with 120 groups. When four or five members contribute, recovery is rare even with 120 groups (11 and 2 percent), because the fourth and fifth members each account for a small part of the group outcome. When the test gets it wrong, it almost always underestimates: across all conditions with 120 groups, the estimate is too low in 69 percent of classrooms and too high in only 4 percent.

Recovery is better when the group grade is less noisy (35 percent against 17 percent with 120 groups), when contributions are shared more evenly (32 against 21 percent), and in classes with mixed group sizes rather than uniform groups of six (31 against 22 percent).

The practical implication is that the estimated saturation point should be read as a lower bound. If the test finds that the top three members are significant, an instructor can be reasonably confident that at least three members contribute; a fourth member may still contribute, but too little to be detected with the data at hand. Detecting weaker contributors requires more groups, which in practice means pooling several offerings of the same course.

# 6. Illustration: An Undergraduate and an MBA Cohort

To illustrate what an instructor would see, we compare two of the simulated settings. The first represents an undergraduate cohort where social loafing is prevalent: only the top two members contribute, and the top performer accounts for two-thirds of the group outcome. The second represents an engaged MBA cohort: the top four members contribute, and their contributions are shared fairly evenly. Both use mixed group sizes of 3 to 6 and the lower level of group-level noise. Table 1 reports how often each member is found to be significant across 500 simulated classrooms of 60 groups each.

**Table 1. Share of simulated classrooms in which each ranked member tests significant (60 groups)**

| Member rank | Undergraduate: true weight | Undergraduate: marginal test | Undergraduate: incremental test | MBA: true weight | MBA: marginal test | MBA: incremental test |
| --- | --- | --- | --- | --- | --- | --- |
| 1 | 0.67 | 100% | 100% | 0.31 | 98% | 99% |
| 2 | 0.33 | 100% | 68% | 0.27 | 100% | 89% |
| 3 | 0 | 93% | 14% | 0.23 | 99% | 55% |
| 4 | 0 | 59% | 7% | 0.20 | 93% | 28% |
| 5 | 0 | 25% | 6% | 0 | 48% | 7% |
| 6 | 0 | 10% | 5% | 0 | 15% | 7% |

*Notes:* Averaged over whole-mark and banded grading. Ranks 5 and 6 are tested only on groups with at least that many members.

In the undergraduate cohort, the marginal test finds the third-ranked member significant in 93 percent of classrooms and the fourth-ranked member in 59 percent, even though neither contributes anything. An instructor relying on the marginal test would conclude that the top four or five members contribute, and the test overestimates the saturation point in 92 percent of classrooms. The incremental test, by contrast, reports the third and fourth members as significant in only 14 and 7 percent of classrooms, and it identifies the saturation point correctly in 59 percent of classrooms (77 percent with 120 groups).

The MBA cohort tells a different story. Here the third and fourth members genuinely contribute, but each accounts for only around a fifth of the group outcome. The incremental test detects the third member in 55 percent of classrooms and the fourth in only 28 percent, so it usually concludes that two or three members contribute. In other words, it errs on the side of caution. The marginal test detects the fourth member far more often, but only because it flags almost every member, contributing or not – including the non-contributing fifth member in 48 percent of classrooms.

The comparison highlights why a single rule for group size is unhelpful. Two cohorts with the same group sizes can have very different contribution structures, and the incremental test separates them where the marginal test does not. We also experimented with the contribution weights of Section 3.5 on individual simulated classrooms. The estimated weights varied considerably from one classroom to the next and often bore little resemblance to the true weights; for example, in one simulated MBA classroom, a weight of 0.75 was attributed to the second-ranked member when the true weights were close to equal. We therefore treat the weights as exploratory only.

The two cohorts are included as demonstration datasets in the GroupWork Optimiser, so that instructors can try the tool before uploading their own data.

## 7. The GroupWork Optimiser

To make the procedure accessible to educators who do not use statistical software, we provide the GroupWork Optimiser, a free web-based tool. It runs in a web browser and requires no installation, account or programming.

**Input.** The instructor uploads a single CSV file with one row per student and four columns: a student identifier, a group identifier, the student’s individual grade, and the group’s assignment grade. The individual grade can be any measure of individual performance, such as the weighted average of quizzes and the final exam. Identifiers can be pseudonyms, as the procedure only uses grades and group membership.

**Output.** For each member rank, the tool reports the incremental test statistic, its p-value and the number of groups tested, together with the estimated saturation point. Based on the results in Section 5, results from classes with fewer than 30 groups should be treated with caution, and users should keep in mind that the estimated saturation point is a lower bound: members ranked below it may still contribute, but too little to be detected.

**Demonstration data.** The undergraduate and MBA cohorts of Section 6 are built into the tool so that instructors can explore the output before uploading their own data.

**Interpreting results.** A saturation point that is smaller than the group size used in the course suggests that the lower-ranked members are not leaving a detectable trace on the group assignment. This is a prompt to look more closely – for example, through peer assessment, or by trialling smaller groups in a later offering – rather than proof of free riding. Note also that a course with groups of four can only test up to the fourth member. To learn whether a different group size would work better, instructors need data from several offerings, or from classes that use different group sizes.

**Availability.** The tool is freely available at [URL to be added].

*Note for the authors:* confirm that the tool implements the incremental test of Section 3.3 rather than the marginal test, and whether uploaded files are processed entirely within the browser. If so, add a sentence stating that no student data leave the instructor’s computer.

## 8. Discussion and Conclusion

The objective of this paper was to provide educators with a quantitative tool to determine which group members contribute to the outcome of a group assignment. We hypothesized that: (1) the ranking of a group’s performance is related to the academic rankings of its members; and (2) the relevance of a member’s impact on the group outcome can be statistically determined. Using simulated classrooms in which the true contribution of each member is known, we find that the second hypothesis holds only if the question is asked correctly.

The most important finding is a cautionary one. The intuitive approach – ranking groups by their fifth-best member and checking whether this ranking matches the group assignment ranking – does not tell us whether the fifth member contributes. It tells us whether the fifth member belongs to a good group. In our simulations, this marginal approach reported a non-contributing member as significant in up to two-thirds of classrooms, and the problem became worse, not better, as the number of groups increased. Any analysis of group work that relates group outcomes to the abilities of individual members one at a time is therefore likely to overstate how many members contribute.

The incremental test addresses this by asking whether each member adds anything beyond the members ranked above them. It keeps false alarms close to the nominal 5 percent level, and it handles the tied grades that are common in practice. The price of this caution is power. Members who contribute a modest share of the group outcome are hard to detect without a large number of groups, so the estimated saturation point is best interpreted as a lower bound: the instructor can be confident that at least this many members contribute. For a single class of 15 groups, the test will rarely find more than the top one or two members, so instructors will gain the most from pooling several offerings of the same course.

When the tool does find that only the top few members matter, there are a few reasons why this may be the case. It may be difficult to coordinate a group of five or more individuals to complete a project, and it naturally results in the top few individuals doing the bulk of the group work. Alternatively, it is possible that when there are more members in a group, social loafing and free-riding are more rampant among the less academically inclined group members (Rosales and Soldner 2018). Finally, members beyond the top few may be contributing to the group assignment but having their work revised by the higher-ranked members. Regardless of the driver, the top-ranked members have the most to lose during a group task, as they have a higher grade average than their group peers, and so will be better motivated to contribute. Similar to the findings of Cheng, Lam, and Chan (2008), high-achieving students suffer the most when there is social loafing from other members of the group.

We stress that a member who leaves no detectable trace on the group grade is not necessarily a free-rider or social loafer. The result could also be due to issues with coordinating large groups, better performing students revising the work of other members, or simply a contribution that is too small to be detected. Moreover, the tool measures contribution to the assessed output, not learning; a weaker student may learn a great deal from working with stronger peers even if their contribution is not visible in the group grade.

The study has several limitations. The simulation assumes that the group outcome is a weighted sum of the members’ abilities, and real groups may involve synergies, a division of tasks, or skills that are not captured by individual assessments. Individual grades are also an imperfect measure of the ability that matters for group work. These assumptions do not affect the validity of the test itself, which does not depend on how groups produce their work, but they do affect how its results should be interpreted. Future research could apply the tool to real cohorts across cultures, programs and disciplines, compare randomly assigned and self-selected groups, and study how team governance structures affect the number of members who contribute.

In summary, there is unlikely to be a single optimal group size for all classrooms. The GroupWork Optimiser allows each instructor to examine their own cohort, using grades they already hold, and to make group-size decisions based on local evidence rather than universal rules of thumb.

# Appendix: Replication

The simulation is fully reproducible. Each of the 320 conditions draws from its own seeded random number stream, with 500 replications per condition and 499 permutations per test. Code for both the marginal and the incremental tests, and for the demonstration datasets, is available from the corresponding author.